\pdfoutput=1
\documentclass[conference]{IEEEtran}
\IEEEoverridecommandlockouts

\usepackage{cite}
\usepackage{amsmath,amssymb,amsfonts}
\usepackage{amsthm}
\usepackage{algorithmic}
\usepackage{graphicx}
\usepackage{textcomp}
\usepackage{bm}
\usepackage{xcolor}
\usepackage{algorithm}
\usepackage{subcaption}
\usepackage{tikz}
\usetikzlibrary{calc}
\def\BibTeX{{\rm B\kern-.05em{\sc i\kern-.025em b}\kern-.08em
		T\kern-.1667em\lower.7ex\hbox{E}\kern-.125emX}}

\theoremstyle{plain}

\newtheorem{Prop}{Proposition}

\newtheorem{Remark}{Remark} 

\theoremstyle{definition}

\definecolor{orange}{RGB}{255,107,0}

\begin{document}
\setlength{\columnsep}{0.21in}
\title{Constant-Modulus Phase-Quantized MUSIC for Direction-of-Arrival Estimation}
	
\author{
	\IEEEauthorblockN{
		Shaoheng Lin\IEEEauthorrefmark{1}, 
		Luteng Zhu\IEEEauthorrefmark{1}, 
		Yihong Gao\IEEEauthorrefmark{2}, 
		Zhi Liu\IEEEauthorrefmark{1}, and 
		Mingjie Shao\IEEEauthorrefmark{3}\thanks{This work was supported by the National Natural Science Foundation of China under Grant 62401340. Corresponding author: Mingjie Shao (e-mail: mingjieshao@amss.ac.cn).}
	}
	\vspace{1.5mm}
	\\
	\IEEEauthorblockA{\IEEEauthorrefmark{1} Department of Information Science and Engineering, Shandong University, Qingdao, China}
	\IEEEauthorblockA{\IEEEauthorrefmark{2} Department of Electrical and Computer Engineering, The University of Hong Kong, Hong Kong SAR, China}
	\IEEEauthorblockA{\IEEEauthorrefmark{3} State Key Laboratory of Mathematical Sciences, AMSS, Chinese Academy of Sciences, Beijing, China}
	\vspace{1.5mm}
	\\
	\IEEEauthorblockA{\footnotesize \{shaohenglin@mail.sdu.edu.cn, lutengzhu@mail.sdu.edu.cn, u3630843@connect.hku.hk, liuzhi@sdu.edu.cn, mingjieshao@amss.ac.cn\}}
}
\maketitle
\begin{abstract}
Direction-of-Arrival (DoA) estimation is a fundamental topic in array signal processing with wide applications. Recent advances in large-scale antenna arrays enable increasingly high angular resolution, but its fully digital implementation suffers from excessive hardware and power costs. Phased arrays with low-resolution phase shifters offer a power-efficient solution but impose constant-modulus and coarse phase-quantized constraints, introducing nonlinear distortion that breaks the linear subspace assumption of conventional DoA estimation methods like multiple signal classification (MUSIC). This paper presents a phase-quantized MUSIC (PQ-MUSIC) algorithm under few-bit phase quantization and derives a performance analysis. Using the Bussgang theorem and a classical series expansion for Gaussian signals through memoryless nonlinearities, we characterize the nonlinear distortion covariance matrix and reveal an asymptotic subspace decomposition property in the large-scale antenna regime, showing that the distortion decomposes into a constructive component within the DoA signal subspace, a diminishing component orthogonal to it, and an uncorrelated noise component. 
Numerical results validate that PQ-MUSIC can achieve accurate DoA estimation, with 3-bit quantization yielding competitive performance compared to continuous-phase shifters.	
\end{abstract}
	
\section{Introduction}
	
Direction-of-Arrival (DoA) estimation is a fundamental task in array signal processing, playing an essential role in various applications by enabling the extraction of spatial information from sensor array measurements. This capability supports high-resolution target localization and adaptive beamforming in radar, wireless communications, acoustic sensing, and other advanced signal processing systems (see, e.g., \cite{rusek2013scaling, lu2014overview, swindlehurst2014millimeter} for a comprehensive review). Recent advances in large-scale antenna arrays enable increasingly high angular resolution. However, fully digital architectures of massive multiple-input multiple-output (MIMO) require a high-resolution radio-frequency (RF) chain and analog-to-digital converters (ADCs) for each antenna, leading to prohibitively high hardware and power costs \cite{choi2016near, jacobsson2017quantized,shao2026onebit}. To address this issue, phased array architectures have emerged as a promising alternative \cite{elayach2014spatially, sohrabi2016hybrid}. By shifting spatial processing to the analog domain through {\it low-resolution discrete phase shifters}, phased arrays significantly reduce the need for power-hungry RF chains, providing a fundamentally power-efficient solution.
	
However, this hardware efficiency comes at the cost of severe physical constraints on the signals. The use of low-resolution discrete phase shifters inherently discards all amplitude information due to a constant-modulus constraint while introducing coarse phase quantization \cite{mo2015capacity, jacobsson2017quantized}. The nonlinearity from phase quantization disrupts the linear covariance assumption essential for conventional high-resolution DoA techniques, such as multiple signal classification (MUSIC) \cite{schmidt1986multiple} and estimation of signal parameters via rotational invariance techniques (ESPRIT) \cite{roy1989esprit}. The quantization error generates spatial harmonics that disrupt the orthogonality between the signal and noise subspaces, potentially leading to false peaks that obscure true target directions. DoA estimation has been studied using 1-bit ADCs \cite{barshalom2002doa, sedighi2021performance}, where quantization is performed independently on the in-phase and quadrature components. Phase quantization includes 1-bit quantization as a special case, both of which suffer from amplitude loss. Furthermore, phase quantization presents a unique analytical challenge due to the dimension coupling between the in-phase and quadrature components. To the best of our knowledge, there has been limited exploration of how to perform DoA estimation with phase-quantized measurements and the resulting performance implications.
	
This paper proposes a phase-quantized MUSIC (PQ-MUSIC) algorithm for DoA estimation with low-resolution phase-only measurements \cite{wang2016multiuser} and provides a performance analysis. We combine the Bussgang theorem \cite{bussgang1952crosscorrelation} with classical analysis of Gaussian signals through memoryless nonlinearities \cite{middleton1960introduction,price1958useful} to characterize the nonlinear distortion covariance induced by phase quantization.

We reveal an asymptotic subspace decomposition property. As the array dimensions increase in massive MIMO systems, the nonlinear distortion caused by phase quantization can be decomposed into three parts. These comprise a constructive term within the DoA signal subspace, a diminishing term asymptotically orthogonal to the true signal directions, and an uncorrelated noise component. This key finding provides a theoretical guarantee that the PQ-MUSIC algorithm can distinguish the DoAs effectively.
Simulation results verify that  under low-resolution phase quantization, PQ-MUSIC achieves promising DoA estimation in massive MIMO systems. In particular, our simulations illustrate that under 3-bit phase quantization, the PQ-MUSIC achieves competitive estimation accuracy compared to the baseline established by continuous constant-modulus measurements.		
	
\section{Phase-Quantized DoA Estimation}
	
\subsection{Signal Model}
We consider a uniform linear array (ULA) comprising $M$ omnidirectional receive antennas with an inter-element spacing of $d$. Assume $K$ narrowband far-field sources emit signals to the array from distinct angles  $\boldsymbol{\theta} = [\theta_1, \dots, \theta_K]^T$, where $K < M$.
Let $\mathbf{y}(t) \in \mathbb{C}^{M \times 1}$ denote the unquantized received signal vector at the $t$-th snapshot ($t=1,\dots,T$), which can be expressed as
\begin{equation}
		\mathbf{y}\left(t\right) = \sum_{k=1}^{K}\mathbf{a}\left(\theta_{k}\right)s_{k}\left(t\right) + \mathbf{n}\left(t\right) = \mathbf{A}\left(\boldsymbol{\theta}\right)\mathbf{s}\left(t\right) + \mathbf{n}\left(t\right),
\end{equation}
where $\mathbf{s}(t) \sim \mathcal{CN}(\mathbf{0}, \mathbf{R}_s)$ encapsulates the complex-valued source signals with the covariance matrix $\mathbf{R}_s = \mathbb{E}[\mathbf{s}(t)\mathbf{s}^H(t)] = \mathrm{diag}(\sigma_1^2, \dots, \sigma_K^2)$, in which $\sigma_k^2$ denotes the average power of the $k$-th source signal, and $\mathbf{n}(t) \sim \mathcal{CN}(\mathbf{0}, \sigma_{n}^{2}\mathbf{I}_{M})$ represents the additive white Gaussian noise (AWGN). The array manifold matrix is given by $\mathbf{A}(\boldsymbol{\theta}) = [\mathbf{a}(\theta_{1}),\dots,\mathbf{a}(\theta_{K})]$, with the steering vector $\mathbf{a}(\theta_k)$ defined by
\begin{equation}
		\mathbf{a}\left(\theta_k\right) = \left[1, e^{j\frac{2\pi d}{\lambda} \sin\left(\theta_k\right)}, \dots, e^{j\frac{2\pi d}{\lambda}\left(M-1\right)\sin\left(\theta_k\right)}\right]^{T},
\end{equation}
where $\lambda$ denotes the carrier wavelength.

Assuming the ULA is equipped with discrete phase shifters, the received signal is quantized into
\begin{equation}
	\mathbf{Z} = \mathcal{Q}\left(\mathbf{Y}\right),
\end{equation}
where $\mathcal{Q}(\cdot)$ is the $B$-bit constant-modulus phase quantizer. With $Q = 2^B$ discrete states, the quantization alphabet is given by
\begin{equation}
	\mathcal{A} = \left\{ e^{j\left(\frac{2\pi q}{Q} + \frac{\pi}{Q}\right)} \;\middle|\; q=0,1,\dots,Q-1 \right\}.
\end{equation}
The quantizer maps each unquantized element $y$ to its nearest state in $\mathcal{A}$, yielding
\begin{equation}
	{\cal Q}\left(y\right) = \begin{cases}
		e^{j\phi}, & \mbox{if } y\neq 0, \\
		e^{j\frac{\pi}{Q}}, & \mbox{otherwise},
	\end{cases}
\end{equation}
where $\phi$ is the closest element to $\angle y$ in $\mathcal{A}$.

The problem is to estimate the DoAs $\bm \theta$ from phase-quantized and noisy measurement $\mathbf{Z}$. The phase quantization loses the amplitude information, and the phase is quantized into finite states. These dual nonlinear effects raise challenges for DoA estimation. Conventional DoA estimation methods without quantization such as MUSIC \cite{schmidt1986multiple} and ESPRIT \cite{roy1989esprit} rely on the availability of the full-precision unquantized sample covariance matrix 
\begin{equation}
	\hat{\mathbf{R}}_{y} = \frac{1}{T} \mathbf{Y} \mathbf{Y}^{H}.
\end{equation}
However, the covariance matrix $\mathbf{R}_y$ is no longer available under the phase quantization. Only the phase-quantized sample covariance matrix
\begin{equation}
	\hat{\mathbf{R}}_{z} = \frac{1}{T} \mathbf{Z} \mathbf{Z}^{H}.
\end{equation}
is accessible. 

\section{Proposed PQ-MUSIC Algorithm} \label{sec:algorithm}
\label{sec:Alg}
	
Our goal is to estimate the DoAs $\bm \theta$ from the phase-quantized sample covariance matrix $\hat{\mathbf{R}}_{z}$. We conduct an eigenvalue decomposition (EVD) on $\hat{\mathbf{R}}_{z}$ and express it as
\begin{equation}\label{eq:evd}
	\hat{\mathbf{R}}_{z} = \hat{\mathbf{U}}_{s}\hat{\boldsymbol{\Lambda}}_{s}\hat{\mathbf{U}}_{s}^{H} + \hat{\mathbf{U}}_{n}\hat{\boldsymbol{\Lambda}}_{n}\hat{\mathbf{U}}_{n}^{H},
\end{equation}
where $\hat{\boldsymbol{\Lambda}}_{s} = \mathrm{diag}(\hat{\lambda}_1, \dots, \hat{\lambda}_K)$ is a diagonal matrix comprising the $K$ dominant eigenvalues in descending order, and $\hat{\mathbf{U}}_{s} \in \mathbb{C}^{M \times K}$ is composed of the corresponding eigenvectors spanning the DoA signal subspace. Similarly, $\hat{\boldsymbol{\Lambda}}_{n} = \mathrm{diag}(\hat{\lambda}_{K+1}, \dots, \hat{\lambda}_M)$ contains the remaining $M-K$ smallest eigenvalues, and $\hat{\mathbf{U}}_{n} \in \mathbb{C}^{M \times (M-K)}$ spans the subspace corresponding to both quantization and background noise. Here, we assume that the phase-quantized noise subspace $\hat{\mathbf U}_n$ is asymptotically orthogonal to the true array manifold $\mathbf A(\boldsymbol{\theta})$. This property is established
in Section~\ref{sec:analysis}.
	
The target DoAs can be identified by locating the peaks over the angular domain $\theta$ of the spectrum, given by
\begin{equation}
	P_{\mathrm{PQ-MUSIC}}\left(\theta\right) = \frac{1}{\mathbf{a}^{H}\left(\theta\right)\hat{\mathbf{U}}_{n}\hat{\mathbf{U}}_{n}^{H}\mathbf{a}\left(\theta\right)}.
\end{equation}
The procedure of the proposed PQ-MUSIC framework is summarized in Algorithm \ref{alg:pq_music}.
	
	\begin{algorithm}[htbp]
		\caption{Proposed PQ-MUSIC Algorithm}
		\label{alg:pq_music}
		\begin{algorithmic}[1]
			\renewcommand{\algorithmicrequire}{\textbf{Input:}}
			\renewcommand{\algorithmicensure}{\textbf{Output:}}
			\REQUIRE Phase-quantized observation matrix $\mathbf{Z} \in \mathcal{A}^{M \times T}$, number of sources $K$, and angular search grid $\boldsymbol{\Theta}$.
			\ENSURE Estimated DoAs $\hat{\boldsymbol{\theta}}$.
			\STATE \textbf{Compute} the phase-quantized sample covariance matrix: \\
			$\hat{\mathbf{R}}_{z} = \frac{1}{T} \mathbf{Z} \mathbf{Z}^{H}$.
			\STATE \textbf{Perform} EVD on the covariance matrix $\hat{\mathbf{R}}_{z}$: \\
			$\hat{\mathbf{R}}_{z} = \hat{\mathbf{U}}_{s}\hat{\boldsymbol{\Lambda}}_{s}\hat{\mathbf{U}}_{s}^{H} + \hat{\mathbf{U}}_{n}\hat{\boldsymbol{\Lambda}}_{n}\hat{\mathbf{U}}_{n}^{H}$.
			\STATE \textbf{Extract} the noise subspace matrix $\hat{\mathbf{U}}_{n} \in \mathbb{C}^{M \times (M-K)}$ corresponding to the $M-K$ smallest eigenvalues.
			\FOR{each candidate angle $\theta \in \boldsymbol{\Theta}$}
			\STATE \textbf{Implement} spectrum search\\
			$P_{\mathrm{PQ-MUSIC}}\left(\theta\right) = \frac{1}{\mathbf{a}^{H}\left(\theta\right)\hat{\mathbf{U}}_{n}\hat{\mathbf{U}}_{n}^{H}\mathbf{a}\left(\theta\right)}$.
			\ENDFOR
			\STATE \textbf{Identify} the DoA estimates $\hat{\boldsymbol{\theta}}$ by locating the $K$ highest peaks in $P_{\mathrm{PQ-MUSIC}}\left(\theta\right)$.
			\RETURN $\hat{\boldsymbol{\theta}}$.
		\end{algorithmic}
	\end{algorithm}
	
	\section{Analysis of PQ-MUSIC} \label{sec:analysis}
	
	This section establishes analytical performance bounds of the PQ-MUSIC algorithm when operating within the massive MIMO regime. We derive an explicit expression for the nonlinear distortion to prove its asymptotic spatial orthogonality with the DoA signal subspace, thereby providing a theoretical guarantee for the effectiveness of the algorithm proposed in Section \ref{sec:algorithm}. 
	
	\subsection{Characterization of Nonlinear Distortion}
	
	To investigate the impact of nonlinear quantization, the expected spatial covariance matrix of the $B$-bit quantized observation $\mathbf{R}_z = \mathbb{E}[\mathbf{z}(t) \mathbf{z}^H(t)]$ is decoupled via the Bussgang theorem \cite{bussgang1952crosscorrelation}, yielding the decomposition
	\begin{equation} \label{eq:bussgang_decomp}
		\mathbf{R}_z = \eta_B^2 \mathbf{R}_y + \mathbf{R}_{\mathrm{nl}} + \mathbf{D},
	\end{equation}
	where $\eta_B \le 1$ denotes the Bussgang gain, $\mathbf{R}_y$ is the unquantized spatial covariance matrix defined by
	\begin{equation}\label{eq:Cov_y}
	\mathbf{R}_y = \mathbf{A}\left(\boldsymbol{\theta}\right)\mathbf{R}_s\mathbf{A}^H\left(\boldsymbol{\theta}\right) + \sigma_n^2\mathbf{I}_M,
	\end{equation}
$\mathbf{R}_{\mathrm{nl}}$ is the nonlinear distortion covariance matrix, and  $\mathbf{D} = (1 - \eta_B^2 P_y - [\mathbf{R}_{\mathrm{nl}}]_{i,i})\mathbf{I}_M$ is a  diagonal matrix that represents the uncorrelated quantization noise. 

Following the classical analysis of Gaussian signals through memoryless nonlinearities \cite{middleton1960introduction,price1958useful}, the nonlinear distortion covariance matrix $\mathbf{R}_{\mathrm{nl}}$ admits the series representation
	\begin{equation} \label{eq:rnl_matrix}
		\mathbf{R}_{\mathrm{nl}} = \sum_{m=1}^{\infty} \alpha_{2m+1} \bar{\mathbf{R}}_y \circ \left( \bar{\mathbf{R}}_y \circ \bar{\mathbf{R}}_y^* \right)^{ \circ m},
	\end{equation}
where $\circ$ denotes the Hadamard product, $(\mathbf{X})^{\circ m}$ represents the Hadamard power defined by $[(\mathbf{X})^{\circ m}]_{i,l} = [\mathbf{X}]_{i,l}^m$, and $\alpha_{2m+1}$ represents the real-valued expansion coefficients, $\bar{\mathbf{R}}_y \triangleq \frac{1}{P_y}\mathbf{R}_y$ is the normalized covariance matrix with   $P_y = \sum_{k=1}^{K}\sigma_k^2 + \sigma_n^2$.

Based on the definition of $\mathbf{R}_y$ in \eqref{eq:Cov_y}, we can then express the  elements of $\bar{\mathbf{R}}_y$ explicitly as 
	\begin{equation} \label{eq:ry_element}
		\left[\bar{\mathbf{R}}_y\right]_{i,l} = \sum_{k=1}^K c_k e^{j\frac{2\pi d}{\lambda}\left(i-l\right)\sin\left(\theta_k\right)} + c_n \delta_{i,l},
	\end{equation}
	where
	\[
	\delta_{i,l} = \begin{cases}
		1, & \mbox{if } i = l, \\
		0, & \mbox{otherwise}.
	\end{cases}
	\]
is an indicator for the diagonal elements,  $c_k \triangleq \frac{\sigma_k^2}{\sigma_n^2(1+\xi)}$ and $c_n \triangleq \frac{1}{1+\xi}$, with $\xi \triangleq \frac{1}{\sigma_n^2}\sum_{k=1}^K \sigma_k^2$.

For the off-diagonal element ($i \neq l$), the noise part vanishes, i.e., $\delta_{i,l}=0$, it reduces to 
	\begin{equation} \label{eq:rho_def}
		\rho_{i,l} \triangleq \left[\bar{\mathbf{R}}_y\right]_{i,l} = \sum_{k=1}^K c_k e^{j\frac{2\pi d}{\lambda}\left(i-l\right)\sin\left(\theta_k\right)}.
	\end{equation}
Also, based on \eqref{eq:rnl_matrix}, the element-wise expression of $\mathbf{R}_{\mathrm{nl}}$ can be written as
	\begin{equation} \label{eq:rnl_expansion}
		\left[\mathbf{R}_{\mathrm{nl}}\right]_{i,l} = \sum_{m=1}^{\infty} \alpha_{2m+1} \rho_{i,l} \left( \rho_{i,l} \rho_{i,l}^* \right)^{m}, ~  i \neq l.
	\end{equation}	
	By substituting \eqref{eq:rho_def} into \eqref{eq:rnl_expansion} and leveraging the algebraic identity $\rho_{i,l} \big( \rho_{i,l} \rho_{i,l}^* \big)^{m} = \big(\rho_{i,l}\big)^{m+1} \big(\rho_{i,l}^*\big)^{m}$ alongside the multinomial theorem, we obtain
	\begin{equation} \label{eq:multinomial_expansion}
		\begin{aligned}
			\left[\mathbf{R}_{\mathrm{nl}}\right]_{i,l} &= \sum_{m=1}^{\infty} \alpha_{2m+1} \left( \sum_{k=1}^K c_k e^{j \frac{2\pi d}{\lambda} \left(i-l\right) \sin\left(\theta_k\right)} \right)^{m+1} \\
			&\quad \times \left( \sum_{k=1}^K c_k e^{-j \frac{2\pi d}{\lambda} \left(i-l\right) \sin\left(\theta_k\right)} \right)^{m} \\
			&= \sum_{m=1}^{\infty} \sum_{\mathbf{q} \in \mathcal{I}_m} C_{m,\mathbf{q}} e^{j \frac{2\pi d}{\lambda} \left(i-l\right) \sum_{k=1}^K q_k \sin\left(\theta_k\right)}
		\end{aligned}
	\end{equation}
for $i \neq l$,	where $\mathbf{q} = [q_1, \dots, q_K]^T \in \mathbb{Z}^K$, the term 
	\begin{equation}
		C_{m,\mathbf{q}} = \alpha_{2m+1} \sum_{\mathbf{p}, \mathbf{r}} \frac{\left(m+1\right)! m!}{\prod_{k=1}^K p_k! r_k!} \prod_{k=1}^K c_k^{p_k + r_k},
	\end{equation}
	is the aggregated coefficient, where $  \mathbf{p}, \mathbf{r} \in \mathbb{Z}_{+}^K$ are non-negative integer vectors subject to $\mathbf{p} - \mathbf{r} = \mathbf{q}$, $\|\mathbf{p}\|_1 = m+1$, and $\|\mathbf{r}\|_1 = m$, and
	\begin{equation}
		\mathcal{I}_m = \left\{ \mathbf{q} \in \mathbb{Z}^K \;\middle|\; \sum_{k=1}^K q_k = 1, \, \left\|\mathbf{q}\right\|_1 \le 2m+1 \right\}
	\end{equation}
	denotes the index set.
	
 Next, we classify the harmonic terms in $\mathcal{I}_m $ of the nonlinear distortion covariance matrix $\mathbf{R}_{\mathrm{nl}}$ into two classes: one class aligned with the DoA signal subspace, the remaining as the other class. 	
Specifically, let $\sin\phi_{\mathbf{q}} \triangleq \sum_{k=1}^K q_k \sin\theta_k$ denote the equivalent spatial angle in \eqref{eq:multinomial_expansion}. 
 The index set $\mathcal{I}_m$ can be partitioned into a target DoA-aligned subset 
 \[
 \mathcal{S}_{\mathrm{align},k}^{(m)} \triangleq \{\mathbf{q} \in \mathcal{I}_m \mid \sin\phi_{\mathbf{q}} = \sin\theta_k\}
  \]
  for the $k$-th DoA-aligned component, and the complementary subset 
  \[
  \mathcal{S}_{\mathrm{unalign}}^{(m)} \triangleq \{\mathbf{q} \in \mathcal{I}_m \mid \forall u \in \{1,\dots,K\}, \sin\phi_{\mathbf{q}} \neq \sin\theta_u\}
   \]
   containing the remaining components. 
 As a result, we can decompose the nonlinear distortion covariance matrix $\mathbf{R}_{\mathrm{nl}} $ accordingly, and arrive at the following proposition.
 \begin{Prop}\label{prop:decom}
  The nonlinear distortion covariance matrix $\mathbf{R}_{\mathrm{nl}} $ can be decomposed into three parts
	\begin{equation} \label{eq:rnl_decomp}
		\mathbf{R}_{\mathrm{nl}} = \mathbf{T}_1 + \mathbf{T}_2 + \mathbf{D}_{\mathrm{nl}}.
	\end{equation}
Here, the matrix  
\begin{equation}
\mathbf{T}_1 = \mathbf{A}(\boldsymbol{\theta}) \mathbf{C}_{\mathrm{nl}}' \mathbf{A}^H(\boldsymbol{\theta})
	\end{equation}
represents the harmonic terms aligned with the DoA signal subspace, with $\mathbf{C}_{\mathrm{nl}}'$ being a diagonal matrix whose $k$-th diagonal element is given by
	\begin{equation}
		\left[\mathbf{C}_{\mathrm{nl}}'\right]_{k,k} = \sum_{m=1}^{\infty} \sum_{\mathbf{q} \in \mathcal{S}_{\mathrm{align},k}^{\left(m\right)}} C_{m,\mathbf{q}}.
	\end{equation}
The matrix
	\begin{equation} \label{eq:t2_matrix}
		\mathbf{T}_2 = \sum_{m=1}^{\infty} \sum_{\mathbf{q} \in \mathcal{S}_{\mathrm{unalign}}^{\left(m\right)}} C_{m,\mathbf{q}} \mathbf{a}\left(\phi_{\mathbf{q}}\right) \mathbf{a}^H\left(\phi_{\mathbf{q}}\right)
	\end{equation}
contains the  unaligned components, and 
\[
\mathbf{D}_{\mathrm{nl}} = \sum_{m=1}^{\infty} \alpha_{2m+1} \big[1 - (\sum_{k=1}^K c_k)^{2m+1}\big] \mathbf{I}_M
\]
is a diagonal matrix.  
 \end{Prop} 
\noindent{\it Proof}: The proof of Proposition \ref{prop:decom} is a consequence of arranging the harmonic terms of the off-diagonal elements of $\mathbf{R}_{\mathrm{nl}}$ according to the index sets $\mathcal{S}_{\mathrm{align},k}^{(m)}$ and $\mathcal{S}_{\mathrm{unalign}}^{(m)}$,   together with diagonal elements compensation. 

For  $\mathbf{q} \in \mathcal{S}_{\mathrm{align},k}^{(m)}$, we have $\sin\phi_{\mathbf{q}} = \sin\theta_k$. 
Then, the matrix $\mathbf{T}_1 $ is constructed as 
\begin{equation*}
  \begin{split}
    \mathbf{T}_1 = &~\sum_{k=1}^K \sum_{m=1}^{\infty} \sum_{\mathbf{q} \in \mathcal{S}_{\mathrm{align},k}^{\left(m\right)}} C_{m,\mathbf{q}} \mathbf{a}\left(\theta_k\right) \mathbf{a}^H\left(\theta_k\right)\\
    = &~ \mathbf{A}(\boldsymbol{\theta}) \mathbf{C}_{\mathrm{nl}}' \mathbf{A}^H(\boldsymbol{\theta}),
  \end{split}
\end{equation*}
which coincides with the desired DoA angles $\bm \theta$.

Note that both $\mathbf{T}_1$ and $\mathbf{T}_2$ are constructed with diagonal elements, we introduce the last complementary term $\mathbf{D}_{\mathrm{nl}}$ to ensure that the diagonal elements on both sides of \eqref{eq:rnl_decomp} are equal. \hfill $\blacksquare$

\medskip

Proposition~\ref{prop:decom} implies that the term $\mathbf{T}_1$ aligns with the DoA signal angles $\bm \theta$, the term $\mathbf{D}_{\mathrm{nl}}$ acts as additive noise, and the term $\mathbf{T}_2$ can potentially incur spatial interference by the phase quantization. 
To determine how these series within the term $\mathbf{T}_2$ interact with the DoA signal subspace, we investigate the asymptotic behavior of $\mathbf{T}_2$ in the massive MIMO regime.

	\subsection{Asymptotic Spatial Orthogonality of $\mathbf{T}_2$ in Massive MIMO Regime}
	
	We quantify the energy of the second term $\mathbf{T}_2$ leaking into the DoA signal subspace. Let $\mathbf{x}_2$ denote an equivalent spatial random signal corresponding to the unaligned spatial interferences, such that its covariance satisfies $\mathbb{E}[\mathbf{x}_2\mathbf{x}_2^H] = \mathbf{T}_2$. The linear projection of this interference signal onto the $K$-dimensional DoA signal subspace spanned by $\mathbf{A}(\boldsymbol{\theta})$ is conducted by
	\begin{equation}
	\mathbf{y}_{\mathrm{proj}} = \frac{1}{M}\mathbf{A}^H\left(\boldsymbol{\theta}\right)\mathbf{x}_2.
	\end{equation}
	The leakage of nonlinear distortion into the DoA signal subspace can be quantified by its projection energy, expressed as
	\begin{equation} \label{eq:r_leak}
		\mathbf{R}_{\mathrm{leak}} = \mathbb{E}\left[\mathbf{y}_{\mathrm{proj}}\mathbf{y}_{\mathrm{proj}}^H\right] = \frac{1}{M^2}\mathbf{A}^H\left(\boldsymbol{\theta}\right) \mathbf{T}_2 \mathbf{A}\left(\boldsymbol{\theta}\right).
	\end{equation}
	
	We now formalize the asymptotic spatial orthogonality property by evaluating this projection energy. The result is presented in the following proposition.
	
	\begin{Prop} \label{prop:orth}
		When the array dimension $M \to \infty$, the second term $\mathbf{T}_2$ becomes asymptotically orthogonal to the true array manifold $\mathbf{A}(\boldsymbol{\theta})$. Consequently, the subspace leakage energy vanishes, yielding
		\begin{equation} \label{eq:limit_target}
			\lim_{M \to \infty} \frac{1}{M^2} \mathbf{A}^H\left(\boldsymbol{\theta}\right) \mathbf{T}_2 \mathbf{A}\left(\boldsymbol{\theta}\right) = \mathbf{0}.
		\end{equation}
	\end{Prop}
	
	The proof of Proposition~\ref{prop:orth} is provided in Appendix~\ref{app:Prop2}. Proposition~\ref{prop:orth} establishes the asymptotic spatial orthogonality assumed in Section~\ref{sec:Alg}, thereby providing a theoretical guarantee for the effectiveness of PQ-MUSIC.
	
	\begin{Remark}
		Propositions~\ref{prop:decom} and~\ref{prop:orth} characterize the
		three components of the nonlinear distortion. The term
		$\mathbf{T}_1$ lies in the DoA signal subspace, while
		$\mathbf{D}_{\rm nl}$ acts as spatially uncorrelated noise.
		Meanwhile, $\mathbf{T}_2$ becomes asymptotically orthogonal to the
		DoA signal subspace as $M\to\infty$, and thus has a diminishing
		impact on DoA estimation.
	\end{Remark}

	\section{Simulation Results} \label{sec:simulation}
	
	This section evaluates the empirical performance of the proposed PQ-MUSIC algorithm via Monte Carlo simulations under various system settings. 
	
	\subsection{Simulation Settings}
	
	For the $k$-th target, the input signal-to-noise ratio (SNR) is defined as
	\begin{equation} \label{eq:snr_def}
	\textstyle	\mathrm{SNR} = 10 \log_{10} \left( \frac{\sigma_k^2}{\sigma_n^2} \right),
	\end{equation}
	where $\sigma_k^2$ denotes the average power of the $k$-th source signal, and $\sigma_n^2$ represents the noise power. 
	
	We adopt the root mean square error (RMSE) as the primary performance metric to evaluate the estimation accuracy, which is defined as
	\begin{equation} \label{eq:rmse}
	\textstyle	\mathrm{RMSE} = \sqrt{\frac{1}{R K} \sum_{r=1}^{R} \sum_{k=1}^{K} \left( \hat{\theta}_{k,r} - \theta_k \right)^2},
	\end{equation}
	where $\hat{\theta}_{k,r}$ denotes the estimated DoA of the $k$-th source in the $r$-th Monte Carlo trial, and $\theta_k$ represents the corresponding true DoA. All the results are averaged over $R = 1000$ independent trials.
	
	The default system consists of a ULA with $M = 24$ half-wavelength spaced antennas, $K = 3$ target sources, $T = 100$ snapshots, and an input $\mathrm{SNR}$ of $5$ dB for all targets. As a performance benchmark, we also consider the MUSIC algorithm under continuous constant-modulus phase quantization (hereafter denoted as CCM-MUSIC).
	
	\subsection{RMSE Performance}
	\begin{figure}[!t]
		\centering
		\begin{subfigure}{0.85\linewidth}
			\includegraphics[width=\textwidth]{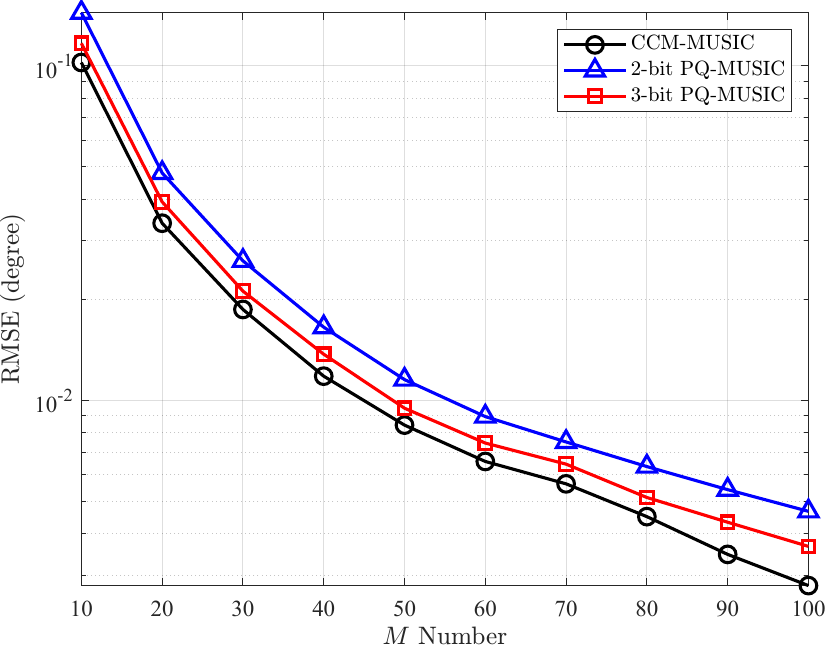}
			\caption{$K=3, \boldsymbol{\theta} =(-20^\circ, 0^\circ, 20^\circ)$}
			\label{fig:rmse_vs_m_a}
		\end{subfigure}
		\begin{subfigure}{0.85\linewidth}
			\includegraphics[width=\textwidth]{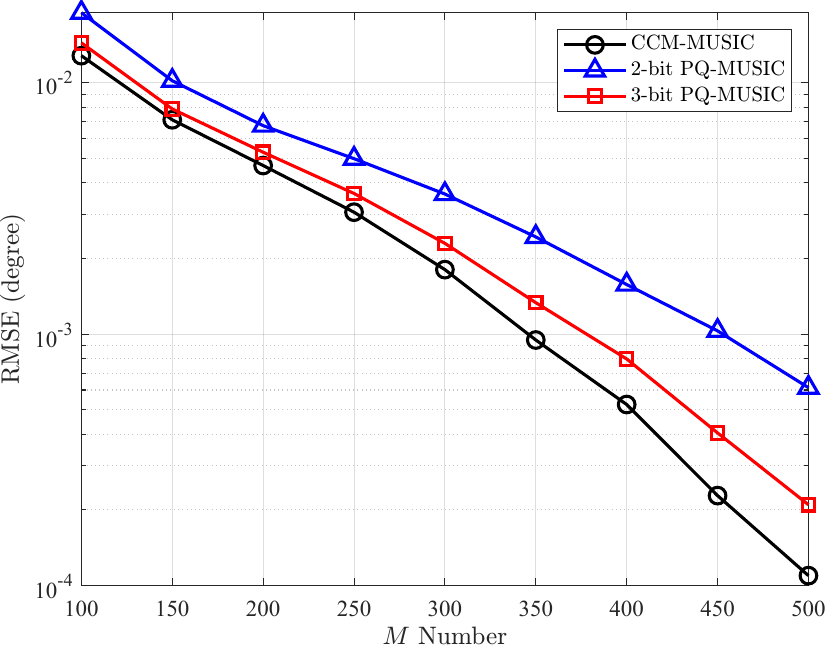}
			\caption{$K=25$, with DoAs uniformly sampled in $[-60^\circ, 60^\circ]$}
			\label{fig:rmse_vs_m_b}
		\end{subfigure}
		\caption{RMSE of DoA estimation versus the number of antennas $M$; $\mathrm{SNR}=5$ dB, $T=200$.}
		\label{fig:rmse_vs_m}
	\end{figure}
	
  Fig. \ref{fig:rmse_vs_m} illustrates the RMSE performance for varying numbers of antennas $M$, where Fig.~\ref{fig:rmse_vs_m}(a) shows a moderate-scale system setting and Fig.~\ref{fig:rmse_vs_m}(b) shows a large-scale system setting. As the array size scales up, all considered algorithms demonstrate  performance improvements. This result agrees with the theoretical predictions in Proposition \ref{prop:orth}, showing that scaling up the array size improves the estimation accuracy. Also, it is observed that as the phase quantization resolution increases, the estimation accuracy also improves. In particular, from Fig.~\ref{fig:rmse_vs_m}(b), it is seen that the PQ-MUSIC shows consistent promising performance in the large-scale ULA systems. 
  With $3$-bit phase quantization, the performance of PQ-MUSIC approaches the CCM-MUSIC baseline in both the moderate-scale setting and the massive-scale setting.
	
	\begin{figure}[!t]
		\centering
		\includegraphics[width=0.85\linewidth]{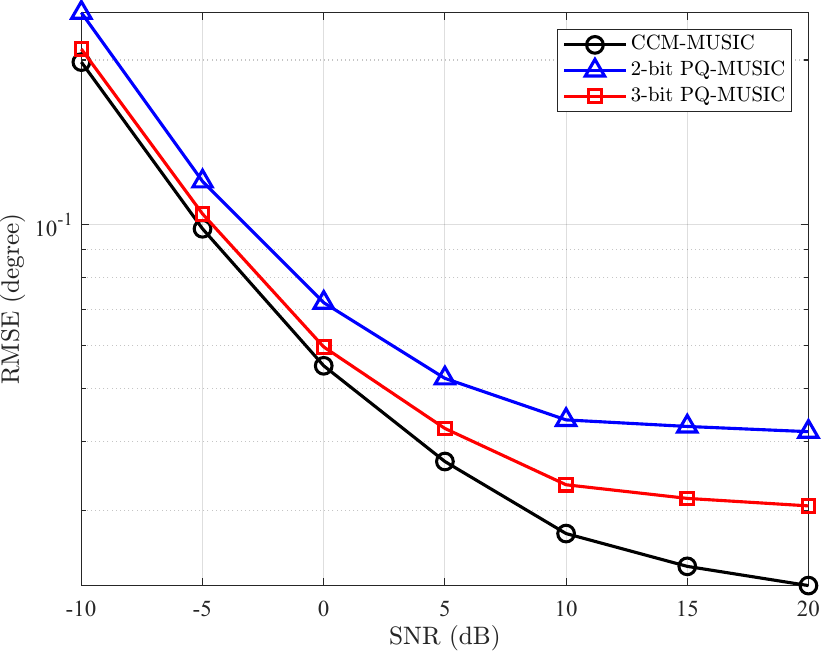}
		\caption{RMSE of DoA estimation versus SNR; $M=24$, $T=100$, $K=3$, $\boldsymbol{\theta} = [-20^\circ, 0^\circ, 20^\circ]^T$.}
		\label{fig:rmse_vs_snr}
	\end{figure}
	
	Fig. \ref{fig:rmse_vs_snr} shows the RMSE performance with respect to the input SNR. It is seen that as the SNR increases, the performance of all the algorithms improves. At low SNRs, the 3-bit PQ-MUSIC achieves performance close to that of the CCM-MUSIC baseline. By comparison, at high SNRs, the nonlinear distortion begins to dominate the estimation performance, and the PQ-MUSIC begins to suffer from error floor. Our empirical experience suggests that with a larger number of antennas, the error floor effect will be alleviated. 
	
	\begin{figure}[!t]
		\centering
		\includegraphics[width=0.85\linewidth]{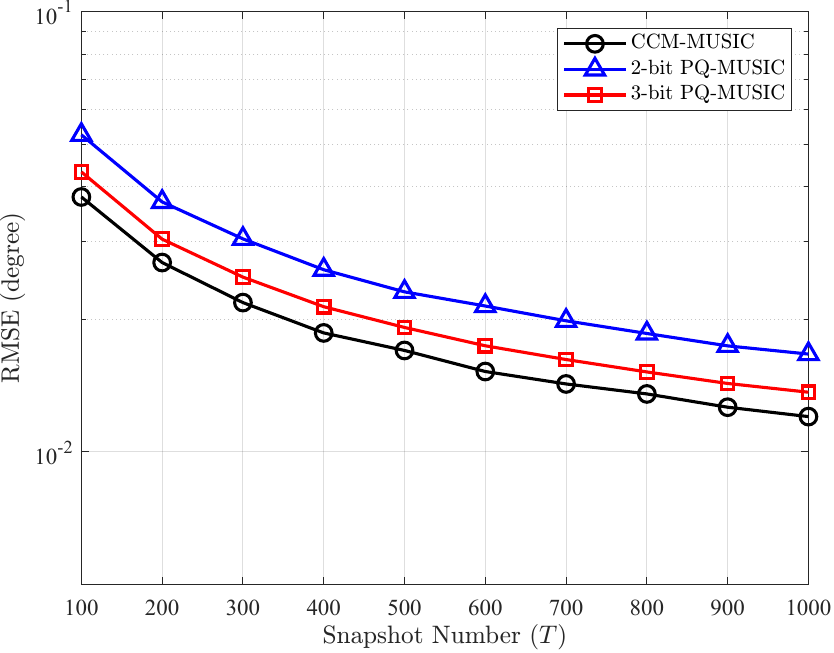}
		\caption{RMSE of DoA estimation versus the number of snapshots $T$; $M=24$, $\mathrm{SNR}=3$ dB, $K=3$, $\boldsymbol{\theta} = (-20^\circ, 0^\circ, 20^\circ)$.}
		\label{fig:rmse_vs_t}
	\end{figure}
	
	Fig. \ref{fig:rmse_vs_t} evaluates the RMSE performance across various snapshot length $T$. The estimation performance for all the considered algorithms improves as the snapshot length  $T$ increases. As $T$ increases, the sample covariance matrix tends to be closer to the true covariance matrix. In addition, it is seen that the performance gap between PQ-MUSIC and CCM-MUSIC remains steady for different numbers of snapshots $T$. 
	Again,  the $3$-bit PQ-MUSIC exhibits a competitive estimation performance with the CCM-MUSIC baseline. 
	
	\begin{figure}[!t]
		\centering
		\includegraphics[width=0.85\linewidth]{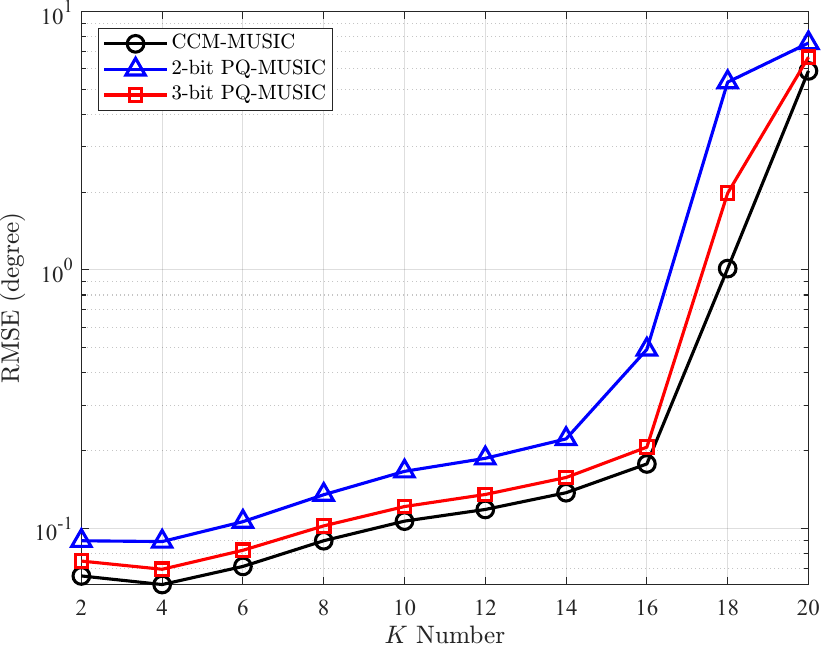}
		\caption{RMSE of DoA estimation versus the number of sources $K$; $M=24$, $T=100$, $\mathrm{SNR}=5$ dB, with $K$ DoAs uniformly distributed in $[-60^\circ, 60^\circ]$.}
		\label{fig:rmse_vs_k}
	\end{figure}
	
	Fig. \ref{fig:rmse_vs_k} shows the estimation performance for varying the number of sources $K$. It is seen that as the number of sources $K$ increases, the estimation problem becomes more challenging, and the RMSEs of all the algorithms degrade. Still, it is seen that the $3$-bit PQ-MUSIC demonstrates comparable performance with the CCM-MUSIC baseline.
	
	\section{Conclusion}
	
	In this paper, we presented a theoretical study of phase-quantized MUSIC for DoA estimation using discrete phase shifters. We conducted a theoretical asymptotic analysis of the nonlinear distortion effects, demonstrating that the distortion decomposes into a constructive signal-space component, a diminishing orthogonal component, and an uncorrelated noise term. 
	This analytical result provided fundamental support for DoA estimation with discrete phase shifters. Through empirical study, we found that using 3-bit phase shifters yielded comparable DoA estimation accuracy to that of continuous-phase shifters.
	
	\appendices
	\section{Proof of Proposition 2} \label{app:Prop2}
	
	To prove \eqref{eq:limit_target}, we analyze the matrix $\mathbf{R}_{\mathrm{leak}}$ element by element for $p, p' \in \{1, \dots, K\}$.
	Based on \eqref{eq:t2_matrix}, the $(p, p')$-th entry is given by
	\begin{equation*} \label{eq:gamma_element}
		\left[\mathbf{R}_{\mathrm{leak}}\right]_{p, p'} = \sum_{m=1}^{\infty} \sum_{\mathbf{q} \in \mathcal{S}_{\mathrm{unalign}}^{\left(m\right)}} C_{m,\mathbf{q}} f_M\left(\theta_p, \phi_{\mathbf{q}}\right) f_M^*\left(\theta_{p'}, \phi_{\mathbf{q}}\right),
	\end{equation*}
	where $f_M(\theta, \phi) \triangleq \frac{1}{M}\mathbf{a}^H(\theta)\mathbf{a}(\phi)$.
	Let $\Delta_{p,\mathbf{q}} \triangleq \frac{2\pi d}{\lambda}(\sin\phi_{\mathbf{q}} - \sin\theta_p)$. The function $f_M(\theta_p, \phi_{\mathbf{q}})$ yields the Dirichlet kernel \cite{rudin1976principles}, expressed as
	\begin{align} \label{eq:dirichlet_kernel}
		f_M\left(\theta_p, \phi_{\mathbf{q}}\right) &= \frac{1}{M} \sum_{i=0}^{M-1} e^{j i \Delta_{p,\mathbf{q}}} \nonumber = e^{j \frac{M-1}{2} \Delta_{p,\mathbf{q}}} \frac{\sin\left(\frac{M \Delta_{p,\mathbf{q}}}{2}\right)}{M \sin\left(\frac{\Delta_{p,\mathbf{q}}}{2}\right)}.
	\end{align}
	Since $\mathbf{q} \in \mathcal{S}_{\mathrm{unalign}}^{(m)}$ implies $\sin\phi_{\mathbf{q}} \neq \sin\theta_p$, and given $d<\lambda/2$, we have $\Delta_{p,\mathbf{q}} \notin \{2\pi v \mid v \in \mathbb{Z} \setminus\{0\} \}$. It follows that $\sin(\Delta_{p,\mathbf{q}}/2) \neq 0$, and the magnitude satisfies the bound
	\begin{equation} \label{eq:dirichlet_bound}
		\left|  f_M\left(\theta_p, \phi_{\mathbf{q}}\right) \right|  \le \frac{1}{M \left| \sin\left(\frac{\Delta_{p,\mathbf{q}}}{2}\right) \right|}.
	\end{equation}
	Applying the Squeeze theorem yields 
	\begin{equation}
	\lim_{M \to \infty} f_M\left(\theta_p, \phi_{\mathbf{q}}\right) = 0. 
	\end{equation}
	Thus, for any fixed $\mathbf{q} \in \mathcal{S}_{\mathrm{unalign}}^{(m)}$, the limit is
	\begin{equation}
		\lim_{M \to \infty} f_M\left(\theta_p, \phi_{\mathbf{q}}\right) f_M^*\left(\theta_{p'}, \phi_{\mathbf{q}}\right) = 0.
	\end{equation}
	Since the correlation-series expansion in (12) is absolutely convergent [16], [17], its coefficients satisfy
	\begin{equation}
		\sum_{m=1}^{\infty} \sum_{\mathbf{q} \in \mathcal{S}_{\mathrm{unalign}}^{\left(m\right)}} \left| C_{m,\mathbf{q}} \right| < \infty.
	\end{equation}
	Since $|f_M(\theta, \phi)| \le 1$, the general term is bounded by
	\begin{equation}
		\left| C_{m,\mathbf{q}} f_M\left(\theta_p, \phi_{\mathbf{q}}\right) f_M^*\left(\theta_{p'}, \phi_{\mathbf{q}}\right) \right| \le \left| C_{m,\mathbf{q}} \right|.
	\end{equation}
	By the Weierstrass M-test \cite{rudin1976principles}, the series converges uniformly. Interchanging the limit and summation, it follows that
	\begin{equation}
		\lim_{M \to \infty} \left[\mathbf{R}_{\mathrm{leak}}\right]_{p, p'} = \sum_{m=1}^{\infty} \sum_{\mathbf{q} \in \mathcal{S}_{\mathrm{unalign}}^{\left(m\right)}} C_{m,\mathbf{q}} \cdot 0 = 0.
	\end{equation}
	Since every entry converges to $0$, $\mathbf{R}_{\mathrm{leak}}$ converges to the zero matrix $\mathbf{0}_{K \times K}$. This completes the proof.
	
	\bibliographystyle{IEEEtran}
	\bibliography{refs}
	
\end{document}